\documentclass[two column]{aastex631}

\usepackage{subfigure}
\usepackage{amsmath}  
\usepackage{graphicx}
\usepackage{array}
\usepackage{hyperref}
\usepackage{upgreek}

\defcitealias{JimenezArranz2026}{JA26}

\begin{document}
\title{Proper Motions of M31 and M33 from \textit{Gaia} DR4: Tighter Constraints on a Milky Way--Andromeda Merger} 
\author[0009-0006-7193-4443]{Hao Wu}
\affiliation{Department of Astronomy, School of Physics, Peking University, Beijing 100871, People’s Republic of China}
\affiliation{Kavli Institute for Astronomy and Astrophysics, Peking University, Beijing 100871, People’s Republic of China}

\author[0000-0003-3250-2876]{Yang Huang}
\affiliation{School of Astronomy and Space Science, University of Chinese Academy of Sciences, Beijing 100049, People’s Republic of China}
\affiliation{National Astronomical Observatories, Chinese Academy of Sciences, Beijing 100101, People’s Republic of China}
\author[0000-0002-7727-1699]{Huawei Zhang}
\affiliation{Department of Astronomy, School of Physics, Peking University, Beijing 100871, People’s Republic of China}
\affiliation{Kavli Institute for Astronomy and Astrophysics, Peking University, Beijing 100871, People’s Republic of China}
\correspondingauthor{Yang Huang: huangyang@ucas.ac.cn;\\Huawei Zhang: zhanghw@pku.edu.cn}

\begin{abstract}
Precise systemic proper motions (PMs) of M31 and M33 are essential for determining the dynamical evolution of the Local Group, yet earlier \textit{Gaia} measurements suffered from large uncertainties and color-dependent offsets. Using \textit{Gaia} DR4 astrometry, we measure the systemic PMs of M31 and M33 from clean samples of 1713 and 1292 disk supergiants. The blue and red subsamples yield mutually consistent systemic PMs in both galaxies, eliminating the large color-dependent discrepancies seen in \textit{Gaia} DR3. Tests on our M31 parent catalog further demonstrate the importance of stringent member selection in systemic PM measurements, as residual Milky Way (MW) foreground disk contamination can introduce substantial systematic biases, particularly in $\mu_\delta$ for the red and full samples. Combining both subsamples and using background quasars to correct for the zero-point offsets, we derive a heliocentric systemic PM of $(\mu_{\alpha^*}, \mu_\delta) = (+36.57 \pm 2.15, -24.93 \pm 2.29)\,\mu\mathrm{as\,yr}^{-1}$ for M31, in agreement with previous \textit{Gaia} DR3 and Hubble Space Telescope measurements but with a three- to fourfold improvement in precision. In the Galactocentric frame, M31 has a transverse velocity of $V_{\rm trans} = 19.4 \pm 7.8\,\mathrm{km\,s}^{-1}$, reinforcing a nearly radial approach toward the MW. For M33, we obtain a heliocentric systemic PM of $(\mu_{\alpha^*}, \mu_\delta) =(+58.41 \pm 2.51, +10.34 \pm 2.39)\,\mu\mathrm{as\,yr}^{-1}$, the most precise measurement to date. With these updated PMs, we reassess the future orbital evolution of the MW--M31 system, finding a merger probability of $94.3\%$ within the next $10\,\mathrm{Gyr}$ and a median merger time of $5.1^{+1.8}_{-0.6}\,\mathrm{Gyr}$. Across M31's full $3\sigma$ PM uncertainty range, the merger probability within $10\,\mathrm{Gyr}$ remains between $88.6\%$ and $98.1\%$, demonstrating the robustness of this prediction.
\end{abstract}


\section{Introduction} \label{sec:intro}

The systemic proper motions (PMs) of the Andromeda galaxy (M31) and its most massive satellite, the Triangulum galaxy (M33), are key observables for understanding the dynamics of the Local Group (LG). The distances and line-of-sight velocities of both galaxies are well determined, whereas their transverse velocities remain substantially less well constrained. At a distance of 800~kpc, a difference of only $10\,\mu\mathrm{as}\,\mathrm{yr}^{-1}$ in PM corresponds to $38\,\mathrm{km}\,\mathrm{s}^{-1}$ in transverse velocity. The transverse velocity of M31 relative to the Milky Way (MW) constrains the orbital angular momentum of the pair and enters timing-argument estimates of the LG mass \citep[e.g.,][]{Kahn1959,vdm2012a,Benisty2022}. Additionally, the motion of M33 relative to M31 helps distinguish between a first-infall orbit \citep{Patel2017,vdm2019,Patel2025} and a past close encounter that could have warped M33's disk and enhanced star formation in the outer disks of both galaxies about 2~Gyr ago \citep{McConnachie2009,Bernard2012}. These measurements are also key to predicting the future of the LG: the probability of a MW--M31 merger within 10~Gyr is particularly sensitive to the adopted transverse motion of M31 \citep{vdm2012b,Sawala2025,Wu2026}.

Direct PM measurements of M31 and M33 have progressed from Very Long Baseline Array (VLBA) observations of water masers in M33 \citep{Brunthaler2005} and multi-epoch \textit{Hubble Space Telescope} (HST) imaging of M31 \citep{Sohn2012,vdm2012a} to wide-field \textit{Gaia} astrometry of luminous stars across both disks \citep{vdm2019}. Analyses of \textit{Gaia} EDR3 and DR3, however, revealed a large discrepancy in the systemic PM of M31 inferred from blue and red supergiant samples. The blue sample favored a predominantly radial approach toward the MW, whereas the red sample implied a substantially larger transverse velocity \citep{Salomon2021,Rusterucci2024}. \citet{Wu2025b} traced this discrepancy primarily to systematic offsets between the five- and six-parameter (5p and 6p) astrometric solutions. After correcting for these effects, the PMs inferred from blue and red supergiants agreed within $1\sigma$. Using stars with high-quality 5p solutions, \citet{Wu2025b} obtained the most precise \textit{Gaia}-based systemic PMs for M31 and M33, with uncertainties of approximately $7$--$10\,\mu\mathrm{as}\,\mathrm{yr}^{-1}$ per component.

\textit{Gaia} Data Release 4 \citep[DR4;][]{Gaia2016,GaiaDR4Brown2026} nearly doubles the observing baseline from 34 to 66 months, substantially improving the precision of individual stellar PM measurements. It also replaces the separate 5p and 6p solutions of DR3 with a common 6p model for all full astrometric solutions. The model fits the pseudocolor jointly with the five standard astrometric parameters, using photometric color information to constrain the pseudocolor when available \citep{Hernandez2026}. Quasars in \textit{Gaia}-CRF4 show that the PM zero-point is also more uniform across the sky, with variations on scales of a few degrees decreasing from about $11\,\mu\mathrm{as}\,\mathrm{yr}^{-1}$ in DR3 to about $4\,\mu\mathrm{as}\,\mathrm{yr}^{-1}$ in DR4 \citep{Lindegren2021,Hernandez2026,GaiaCRF4Klioner2026}. These improvements allow us to revisit the difference between the systemic PMs inferred from blue and red supergiant samples in M31. 
\citet[][hereafter \citetalias{JimenezArranz2026}]{JimenezArranz2026} used a neural network to identify candidate members of M31 and M33 and analyzed both the full candidate samples and blue and red subsamples selected from their color--magnitude diagrams (CMDs), without applying additional criteria to reject foreground stars. For M31, the blue and red supergiant subsamples yielded consistent PMs in right ascension, whereas the declination component inferred from the red subsample was $31\,\mu\mathrm{as\,yr}^{-1}$ more negative than that from the blue subsample, with the full sample yielding an even more negative $\mu_\delta$. In contrast, the PMs inferred from the blue and red subsamples of M33 were in much better agreement. Notably, \citetalias{JimenezArranz2026} estimated an upper limit of approximately 15\% on the MW foreground contamination in their M31 sample. More rigorous membership selection and foreground rejection are therefore essential not only for obtaining reliable systemic PMs of M31 and M33, but also for assessing whether residual MW foreground contamination could account for the negative $\mu_\delta$ offsets reported for their red and full M31 samples.

In this Letter, we measure the systemic PMs of M31 and M33 using \textit{Gaia} DR4 astrometry of blue and red supergiant stars. After applying astrometric quality cuts and stringent foreground removal criteria, we find that the blue and red samples yield consistent systemic PMs for both galaxies. We further show that the negative $\mu_\delta$ offsets in the red and full M31 samples relative to the blue one reported by \citetalias{JimenezArranz2026} can be largely attributed to residual MW foreground contamination. We therefore combine the blue and red samples and correct for local PM zero-point offsets using background quasars. The resulting systemic PMs have formal uncertainties of only approximately $2.2$--$2.5\,\mu\mathrm{as}\,\mathrm{yr}^{-1}$ per component. With these updated PM constraints, the four-body model of \citet{Sawala2025} and \citet{Wu2026} gives a $94.3\%$ probability of a MW--M31 merger within 10~Gyr and a median merger time of $5.1^{+1.8}_{-0.6}$~Gyr. Section~\ref{sec:data} describes the sample selection, Section~\ref{sec:method} outlines the method used to derive the systemic PMs, Section~\ref{sec:result} presents the updated results together with a comparison with \citetalias{JimenezArranz2026} and the revised MW--M31 merger constraints, and Section~\ref{sec:summary} summarizes our conclusions.

\section{Data}\label{sec:data}

\begin{figure*}[htbp!]
  \centering
  \includegraphics[width=0.75\textwidth]{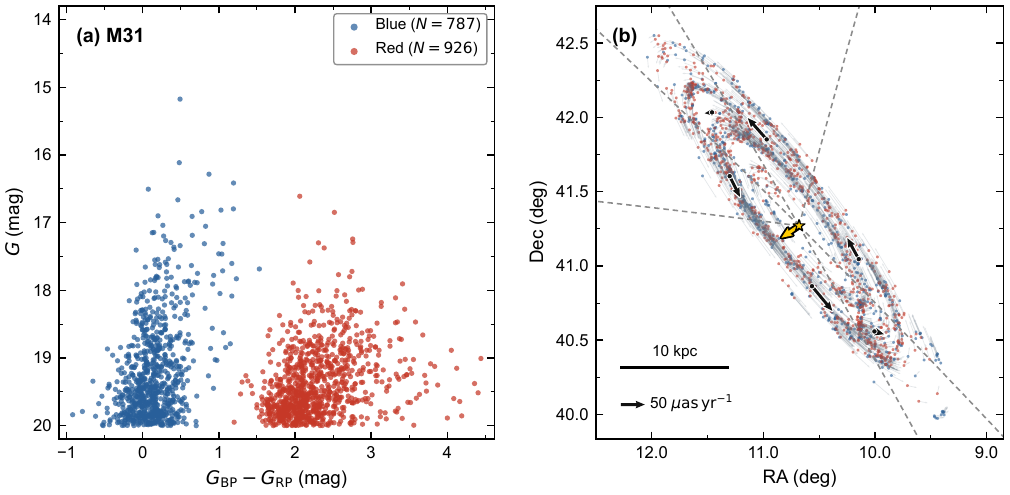}\\[5pt]
  \includegraphics[width=0.75\textwidth]{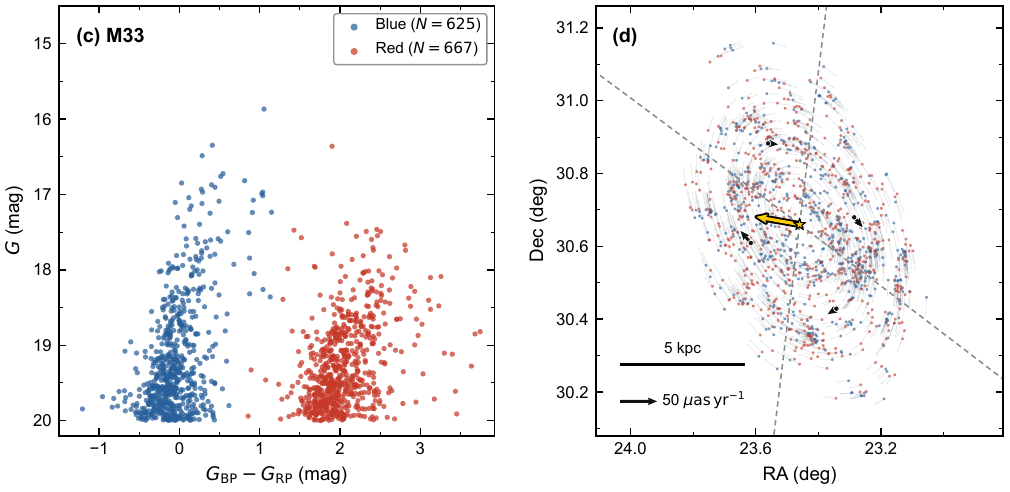}
  \caption{Final \textit{Gaia} DR4 supergiant samples for M31 (top) and M33 (bottom). Panels (a) and (c) show the color--magnitude diagrams of the samples for M31 ($N = 1713$; 787 blue-sample and 926 red-sample stars) and M33 ($N = 1292$; 625 blue-sample and 667 red-sample stars), respectively. Panels (b) and (d) show the corresponding spatial distributions, with dashed gray lines delineating six azimuthal sectors for M31 and four for M33. Thin gray arrows indicate the predicted PM contributed by disk rotation for individual stars. Thick black arrows show the inverse-variance-weighted mean observed PM in each sector after subtraction of the systemic PM, with the same zero-point correction applied to both. The thick yellow arrow originating from the star symbol at each galaxy center represents the systemic PM after zero-point correction. Scale bars are given in the bottom-left corner of panels (b) and (d).}
  \label{fig:sample}
\end{figure*}

Our sample selection largely follows \citet{Wu2025b}, using massive supergiant stars to measure the systemic PMs of M31 and M33. We begin with the same four parent catalogs of blue, yellow, and red supergiant candidates: the spectroscopic compilation of \citet{Massey2016}, the near-infrared-selected red supergiant sample of \citet{Massey2021}, the LAMOST supergiant catalog of \citet{Wu2025a}, and a supplementary blue supergiant sample drawn from the Local Group Galaxies Survey \citep[LGGS;][]{Massey2006,Massey2016} using the color criteria $Q < -0.6$ and $G_{\rm BP} - G_{\rm RP} < 0.5$, with known nonstellar contaminants removed as described in \citet{Wu2025b}. Matching each candidate to its nearest counterpart within $1\arcsec$ in the \textit{Gaia} DR4 \texttt{gaia\_source} table and removing duplicate matches yields 10,129 unique sources in M31 and 10,844 in M33. Retaining only sources with 6p Astrometric Global Iterative Solution (AGIS) solutions from the core astrometric pipeline (\texttt{astrometric\_params} = 95; \citealt{Hernandez2026}) leaves 9496 candidates in M31 and 10,088 in M33, respectively. Following \citet{Wu2025b}, we group blue and yellow supergiant candidates into the blue sample and red supergiant candidates into the red sample. In total, there are 5642 blue and 3854 red sample stars in M31, and 7439 blue and 2649 red sample stars in M33.

To select reliable disk tracers with high-quality astrometry and minimal foreground contamination, we adopt the selection procedure of \citet{Wu2025b}, with modifications tailored to \textit{Gaia} DR4.
For M31, we adopt the same basic parameters as \citet{Wu2025b}: center position $(\alpha_0, \delta_0) = (10.68^\circ, 41.27^\circ)$ \citep{Evans2010}, inclination $i = 77.5^\circ$ \citep{Walterbos1988,deVaucouleurs1991}, and position angle ${\rm PA} = 37.5^\circ$ \citep{Chemin2009,Corbelli2010}. We then clean the sample through the following steps:

Step 1. We retain sources within the projected disk ellipse of
M31, adopting a semimajor axis of $1.8^\circ$. This leaves 9440 sources, consisting of 5587 blue and 3853 red supergiants.

Step 2. We correct the \textit{Gaia} DR4 parallaxes using the \texttt{tentative\_parallax\_bias} zero-point offset ($\varpi_0$; \citealt{Lindegren2026}) via $\varpi_{\rm corr} = \varpi - \varpi_0$, and remove foreground stars inconsistent with the distance of M31 ($784\,{\rm kpc}$; \citealt{Stanek1998}) at the $2\sigma$ level by requiring $\varpi_{\rm corr} - 2\sigma_\varpi < (1/784)\,\mathrm{mas}$. This leaves 8472 sources, consisting of 5110 blue and 3362 red supergiants.

Step 3. To exclude non-single stars and sources with poor astrometric quality, we apply the quality cuts ${\rm RUWE} < 1.4$, \texttt{ipd\_frac\_multi\_peak} $< 2$, and \texttt{ipd\_gof\_harmonic\_amplitude} $< 0.1$ \citep{Fabricius2021,Wu2025b,Ripepi2026}. We further require the DR4 reliability flag \texttt{unreliable\_astrometry == False} and \texttt{astrometric\_gof\_al} $< 5$ \citep{Hernandez2026,Fabricius2026}. This reduces the sample to 4067 sources, consisting of 2362 blue and 1705 red supergiants.

Step 4. To remove sources with significant flux excess in crowded regions, we adopt the updated DR4 color-corrected BP/RP flux excess factor $C^*$ \citep{Riello2021,Fabricius2026,GaiaDR4_Sarro2026}. We retain sources with $|C^*| < 3\sigma_{C^*}(G)$, where $\sigma_{C^*}(G) = 0.003169 + 0.1363\,(G/20)^{18.46}$ is the magnitude-dependent scatter of $C^*$ in \textit{Gaia} DR4 \citep{GaiaDR4_Sarro2026}. This cut leaves 3523 sources, consisting of 2085 blue and 1438 red supergiants.

Step 5. We exclude sources fainter than $G = 20\,{\rm mag}$ to ensure reliable PMs, yielding 1888 sources, consisting of 865 blue and 1023 red supergiants.

Step 6. We adopt the M31 rotation curve derived from supergiant line-of-sight velocities by \citet[Section~3.1.1]{Wu2025b}. Using the disk geometry described above, we project the circular velocity at each star's position onto the sky to predict the contribution of M31's disk rotation to its PM, $\boldsymbol{\mu}_{\rm disk}$, and compute the residual $\Delta\boldsymbol{\mu} = \boldsymbol{\mu}_{\rm obs} - \boldsymbol{\mu}_{\rm disk}$. We then apply the iterative PM selection independently within the 865 blue and 1023 red supergiants from Step 5. Within each subsample, we retain stars that satisfy
\begin{equation}
  \left|\Delta\mu_j - c_j\right| < \mu_{\rm lim} + 2\sigma_{\mu_j}
  \label{eq:pm_cut}
\end{equation}
in both components, $j \in \{\alpha^*, \delta\}$, where $\mu_{\rm lim} = 0.14\,\mathrm{mas\,yr}^{-1}$, corresponding to about $520\,\mathrm{km\,s}^{-1}$ at the distance of M31, and $\sigma_{\mu_j}$ is the PM uncertainty reported in \textit{Gaia} DR4. In each subsample, we initialize $c_j$ as the median residual $\Delta\mu_j$ in each component. After each cut, we update each center as the weighted mean of the retained residuals with weights $1/\sigma_{\mu_j}^2$, and reapply the updated windows to all candidates in that subsample until successive iterations retain the same stars. This leaves 1736 candidates, consisting of 805 blue and 931 red supergiants.

Step 7. Finally, we retain only stars within the radial range where the M31 rotation curve of \citet{Wu2025b} is well constrained ($3.35 \le R \le 22.1\,{\rm kpc}$), yielding a final clean sample of 1713 disk supergiants, consisting of 787 blue and 926 red supergiants. The top row of Fig.~\ref{fig:sample} shows the CMD and spatial distribution of both subsamples in M31.

For M33, we follow the same cleaning procedure as for M31, using the disk geometry adopted by \citet{Wu2025b}. The adopted center is at $(\alpha_0,\delta_0)=(23.46^\circ,30.66^\circ)$ \citep{van2000}, the inclination is $i=54^\circ$ \citep{deVaucouleurs1991}, and the position angle is $\mathrm{PA}=23^\circ$ \citep{deVaucouleurs1991,McConnachie2006}. All 10,088 candidates lie within the projected disk ellipse of semimajor axis $1.0^\circ$. At the adopted distance of 840~kpc \citep{Galleti2004distance,Breuval2023}, the parallax criterion is $\varpi_{\rm corr}-2\sigma_\varpi<(1/840)\,\mathrm{mas}$, leaving 9210 candidates. The astrometric quality, flux excess, and $G<20$~mag cuts leave 2877, 2411, and 1369 candidates, respectively. We then adopt the M33 rotation curve from \citet[Section~3.1.2]{Wu2025b} to subtract the predicted PM due to disk rotation at the position of each star. We subsequently apply Eq.~\ref{eq:pm_cut} separately to the blue and red subsamples, iteratively determining the center of each selection window from the corresponding residual PMs. Following \citet{Wu2025b}, we adopt a narrower window for M33 given its lower rotation speed and shallower gravitational potential. The adopted $\mu_{\rm lim}$ of $0.11\,\mathrm{mas\,yr}^{-1}$ corresponds to about $440\,\mathrm{km\,s}^{-1}$ at the distance of M33. This cut leaves 1300 candidates. Finally, we retain stars within the radial range over which the M33 rotation curve is well constrained, $0.38 \le R \le 8.0\,\mathrm{kpc}$, yielding a final clean sample of 1292 disk supergiants, consisting of 625 blue and 667 red supergiant stars. The bottom row of Fig.~\ref{fig:sample} shows the CMD and spatial distribution of both subsamples in M33.

\section{Method}\label{sec:method}

\citetalias{JimenezArranz2026} used the \textit{Gaia} DR4 stellar PM fields of M31 and M33 to fit the systemic PM of each galaxy jointly with its disk inclination, position angle, and rotation amplitude. These parameters can be degenerate, and jointly fitting all five free parameters can introduce large uncertainties in the systemic PM. To measure the systemic PMs as precisely as possible, we fix the relatively well-constrained disk geometries and rotation curves adopted in Section~\ref{sec:data} and fit only the two systemic PM components of each galaxy, following the kinematic framework of \citet{vdm2019}, \citet{Salomon2021}, \citet{Rusterucci2024}, and \citet{Wu2025b}.
Given the young, kinematically cold nature of massive supergiant stars, we neglect their asymmetric drift and assume circular orbits within each galactic disk. The modeled PM of a supergiant is therefore:
\begin{equation}\label{eq:pm_model}
    \boldsymbol{\mu}^{\rm model} = \boldsymbol{\mu}_{\rm disk} + \boldsymbol{\mu}_{\rm sys},
\end{equation}
where $\boldsymbol{\mu}_{\rm sys} = (\mu_{\alpha^*,{\rm sys}}, \mu_{\delta,{\rm sys}})$ is the systemic PM to be inferred, and $\boldsymbol{\mu}_{\rm disk}$ is the PM contributed by the disk rotation, as introduced in Section~\ref{sec:data}. Specifically, we use the inclined-disk geometry to determine each star's galactocentric radius $R$ and line-of-sight distance
$D$ following \citet{vdm2001}. We then project the circular velocity $V_c(R)$ from the rotation curves of \citet{Wu2025b} onto the sky and use $D$ to convert the projected velocity to PM \citep{vdm2002}.

We infer $\boldsymbol{\mu}_{\rm sys}$ using a Markov Chain Monte Carlo (MCMC) method. For the $k$-th tracer star, the two-dimensional Gaussian probability density function is
\begin{align}\label{eq:pdf}
    &f(\mu_{\alpha^*,k}, \mu_{\delta,k}) = \frac{1}{2\pi\sigma_{\mu_{\alpha^*,k}}\sigma_{\mu_{\delta,k}}\sqrt{1-\rho_k^2}} \times \notag \\
    &\quad \exp\left(-\frac{1}{2(1-\rho_k^2)} \left[
        \frac{\Delta_{\alpha^*,k}^2}{\sigma_{\mu_{\alpha^*,k}}^2}
        + \frac{\Delta_{\delta,k}^2}{\sigma_{\mu_{\delta,k}}^2}
        - \frac{2\rho_k \Delta_{\alpha^*,k}\Delta_{\delta,k}}{\sigma_{\mu_{\alpha^*,k}}\sigma_{\mu_{\delta,k}}}
    \right]\right),
\end{align}
where $\Delta_{\alpha^*,k} = \mu_{\alpha^*,k}^{\rm obs} - \mu_{\alpha^*,k}^{\rm model}$ and $\Delta_{\delta,k} = \mu_{\delta,k}^{\rm obs} - \mu_{\delta,k}^{\rm model}$, $\sigma_{\mu_{\alpha^*,k}}$ and $\sigma_{\mu_{\delta,k}}$ are the \textit{Gaia} DR4 PM uncertainties, and $\rho_k \equiv \texttt{pmra\_pmdec\_corr}$ is the measured correlation between the two components. The total log-likelihood over all $N$ stars in a given sample is
\begin{equation}\label{eq:likelihood}
    \ln \mathcal{L} = \sum_{k=1}^{N} \ln f(\mu_{\alpha^*,k}, \mu_{\delta,k}).
\end{equation}
We sample the posterior distribution with flat priors using \texttt{emcee} \citep{ForemanMackey2013}, running 64 walkers for 500 burn-in steps followed by 5000 production steps. We adopt the posterior median as the best-fit value and the 16th and 84th percentiles as the $1\sigma$ uncertainty interval.

\section{Results and Discussion}\label{sec:result}
\subsection{Consistency between the blue and red samples in \textit{Gaia} DR4}\label{subsec:blue_red}

\begin{figure*}[htbp!]
  \centering
  \includegraphics[width=0.75\textwidth]{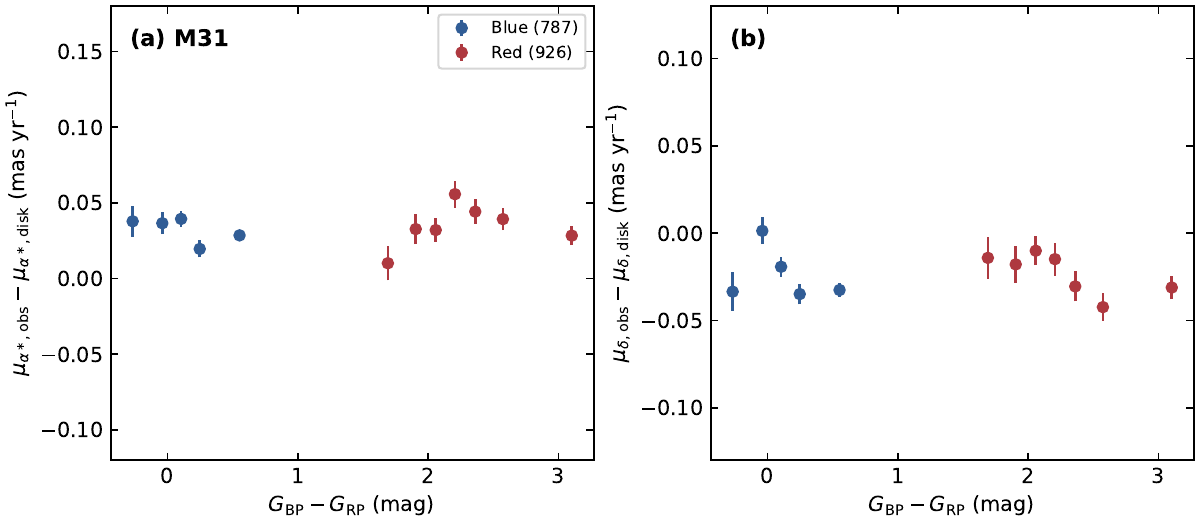}\\[5pt]
  \includegraphics[width=0.75\textwidth]{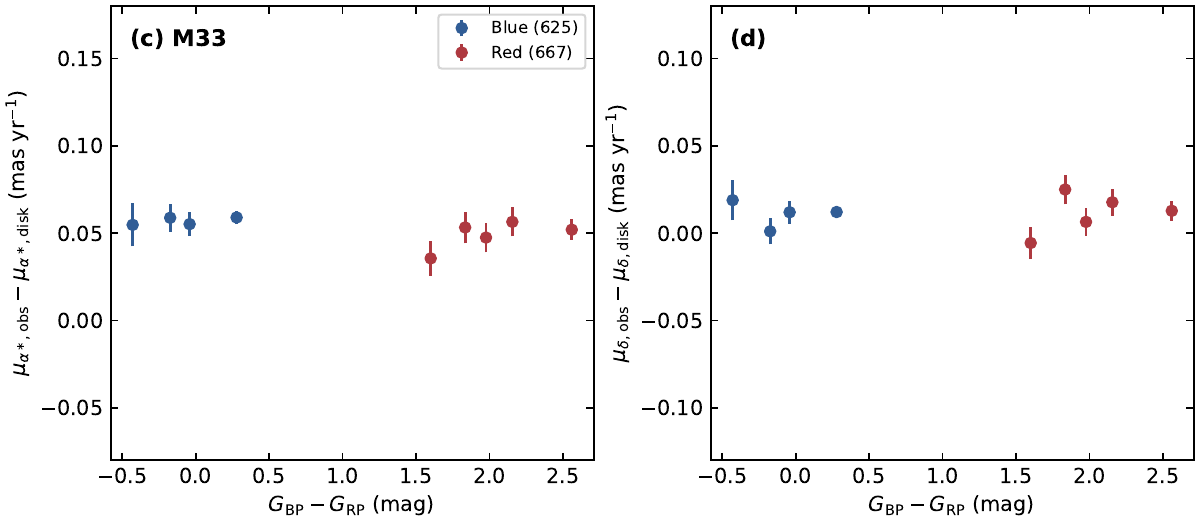}
  \caption{PMs of the blue and red samples as a function of $G_{\rm BP}-G_{\rm RP}$ for M31 (top) and M33 (bottom). Panels (a) and (c) show the right ascension component $\mu_{\alpha^\ast}$, while panels (b) and (d) show the declination component $\mu_\delta$. Blue and red circles represent the blue and red samples, respectively. Each data point represents the weighted mean of the observed \textit{Gaia} DR4 PMs after subtracting the predicted contribution from disk rotation at the position of each star.}
  \label{fig:pm_color}
\end{figure*}

In \textit{Gaia} DR3, \citet{Wu2025b} demonstrated that systematic differences between 5p and 6p astrometric solutions were the primary source of the pronounced discrepancy between the blue- and red-sample PMs of M31. Because \textit{Gaia} DR4 replaces the 5p and 6p split with a unified 6p solution across the core astrometric pipeline \citep{Hernandez2026}, we first test whether any color-dependent systematic offset persists in our cleaned DR4 samples. 
Fig.~\ref{fig:pm_color} shows the observed PMs of M31 and M33 supergiants as a function of $G_{\rm BP}-G_{\rm RP}$, after subtracting the predicted contribution from disk rotation but before applying any PM zero-point correction. For each galaxy, we bin the blue and red samples separately, requiring each bin to contain at least 120 stars and span at least $0.15$~mag. We then compute the inverse-variance-weighted mean of each PM component in each bin. Overall, across both galaxies, the bin means show no significant color trend or systematic offset between the blue and red supergiant samples.

To quantify the differences between the blue and red samples, we independently fit their systemic PMs using the MCMC procedure described in Section~\ref{sec:method}, prior to applying any PM zero-point correction. For M31, the blue and red samples yield $(\mu_{\alpha^*},\mu_\delta)_{\rm blue}^{\rm M31} = (+30.41 \pm 2.41,-26.23 \pm 2.57)$ and $(\mu_{\alpha^*},\mu_\delta)_{\rm red}^{\rm M31} = (+35.80 \pm 3.01,-25.36 \pm 3.24)\,\mu\mathrm{as\,yr}^{-1}$, respectively. The two measurements are largely in line with each other, in contrast to the offsets of tens of $\mu\mathrm{as\,yr}^{-1}$ reported in previous EDR3 and DR3 studies \citep{Salomon2021,Rusterucci2024,Wu2025b}. For M33, the corresponding estimates are $(\mu_{\alpha^*},\mu_\delta)_{\rm blue}^{\rm M33} = (+58.05 \pm 2.92,+10.78 \pm 2.75)$ and $(\mu_{\alpha^*},\mu_\delta)_{\rm red}^{\rm M33} = (+50.47 \pm 3.50,+11.97 \pm 3.34)\,\mu\mathrm{as\,yr}^{-1}$. Given the absence of statistically significant differences between the blue and red samples in either galaxy, we combine the two subsamples for each galaxy to improve the measurement precision. The resulting systemic PMs are $(\mu_{\alpha^*},\mu_\delta)_{\rm all}^{\rm M31} = (+32.49 \pm 1.87,-25.86 \pm 2.01)\,\mu\mathrm{as\,yr}^{-1}$ for M31 and $(\mu_{\alpha^*},\mu_\delta)_{\rm all}^{\rm M33} = (+54.94 \pm 2.25,+11.27 \pm 2.13)\,\mu\mathrm{as\,yr}^{-1}$ for M33.

The improved agreement between the blue and red PMs may be partly attributed to the availability of more reliable photometric effective wavenumbers for our tracers in \textit{Gaia} DR4, enabling a more accurate treatment of chromaticity effects within the unified 6p astrometric solutions \citep{Hernandez2026}. In \textit{Gaia} DR3, 83.6\% of the stars in our final M31 sample and 76.6\% in our final M33 sample lacked reliable Cycle~2 effective wavenumbers and were therefore assigned 6p solutions. For these stars, a default effective wavenumber of $1.43\,\mu\mathrm{m}^{-1}$ was adopted for image centroiding, and an astrometric pseudocolor was fitted jointly with the five standard astrometric parameters to account for residual chromaticity effects \citep{Lindegren2021}. Although this default value is close to the mean effective wavenumber of faint \textit{Gaia} sources \citep{Lindegren2021,Hernandez2026}, it may poorly represent individual stars in our samples, which span a wide color range from blue to very red supergiants. Imperfect chromatic calibration and correlations between the fitted pseudocolor and other astrometric parameters may therefore introduce systematic errors into the DR3 PMs, potentially leading to offsets between the 5p and 6p solutions and, consequently, between the blue and red samples \citep{Wu2025b}.

In DR4, effective wavenumbers derived from Cycle~3 (DR3) BP/RP photometry can be used directly for image centroiding \citep{Hernandez2026}. In our samples, 1710 of 1713 stars in M31 (99.8\%) and 1288 of 1292 stars in M33 (99.7\%) have non-default input effective wavenumbers (\texttt{nu\_eff\_used\_in\_astrometry}), indicating that source-specific photometric color information was used. Although the unified 6p solutions in DR4 still involve fitting a color correction jointly with the five standard astrometric parameters, nearly all of our tracers now benefit from individual photometric effective wavenumbers at the image-centroiding stage. In addition, DR4 adopts a tighter Gaussian prior on the pseudocolor correction and an improved chromatic calibration \citep{Hernandez2026}. Together, these improvements likely contribute to the reduced color-dependent systematics and hence the better agreement between the systemic PMs inferred from the blue and red samples. 
The negative $\mu_\delta$ offsets in the red and full M31 samples relative to the blue one reported by \citetalias{JimenezArranz2026}, however, appear to arise primarily from residual MW foreground contamination, as discussed in Section~\ref{subsec:m31_m33_pm}.

\subsection{Proper motion zero-point offset}\label{subsec:zpt}

\begin{figure*}[htbp!]
  \centering
  \includegraphics[width=0.75\textwidth]{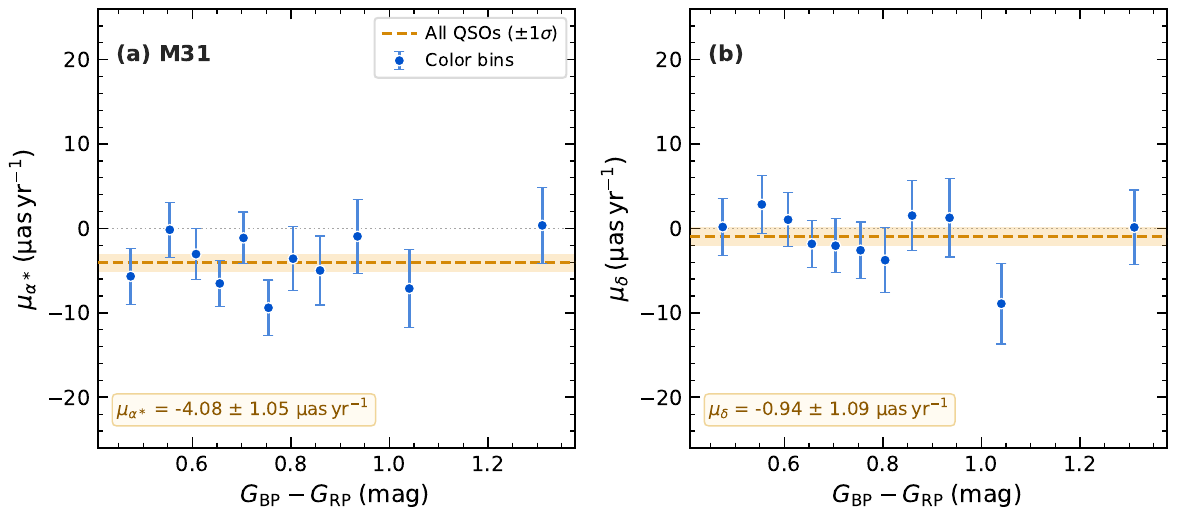}\\[5pt]
  \includegraphics[width=0.75\textwidth]{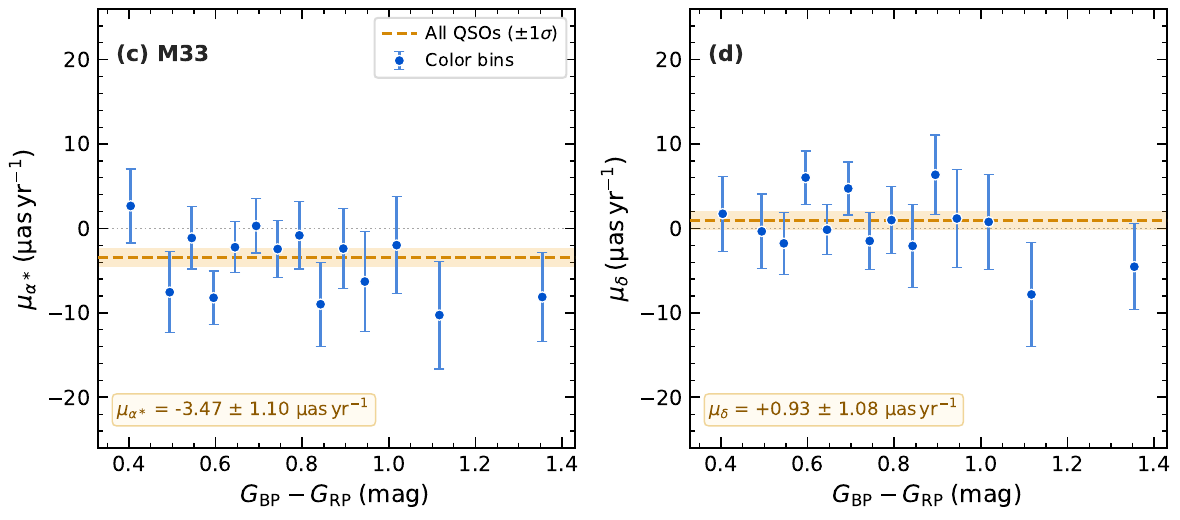}
  \caption{PM zero-point (ZPT) offsets measured from background quasars within $10^\circ$ of M31 (top) and M33 (bottom) as a function of $G_{\rm BP} - G_{\rm RP}$ color. Panels (a) and (c) show the right ascension component $\mu_{\alpha^*}$, and panels (b) and (d) show the declination component $\mu_\delta$. Blue circles with error bars denote the MCMC estimates and $1\sigma$ uncertainties in each color bin. The orange dashed line and shaded band show the ZPT and its $1\sigma$ uncertainty inferred from the full quasar sample in each field, with exact values labeled in the bottom-left corner of each panel. The gray dotted line marks zero PM.}
  \label{fig:qso_zpt}
\end{figure*}

Studies have shown that local PM zero-point (ZPT) offsets still persist in \textit{Gaia} DR4, though at a substantially reduced level compared with DR3 \citep{Hernandez2026,GaiaCRF4Klioner2026,JimenezArranz2026}. 
Following \citet{Wu2025b}, we use background quasars within $10^\circ$ of the center of each galaxy to estimate the local ZPT.
Quasars have negligible intrinsic PMs due to their extragalactic nature, so their observed PMs directly trace the local ZPT offset. Such a relatively large aperture ensures a sufficiently large sample to investigate whether the PM ZPT exhibits any color dependence. In the M31 field, we cross-match \textit{Gaia}-CRF4 \citep{GaiaCRF4Klioner2026} with the quasar catalog of \citet{Liao2019} using a matching radius of $1\arcsec$, yielding 7563 sources. We then apply two of the astrometric quality cuts used for the supergiants, requiring \texttt{unreliable\_astrometry == False} and \texttt{astrometric\_gof\_al} $< 5$. Of the 6699 remaining sources, 10 also appear in our M31 supergiant catalogs with the same DR4 \texttt{source\_id}. We exclude these overlaps, leaving 6689 quasars for the ZPT offset correction.

Following \citet{Wu2025b}, we first examine whether the PM ZPT offset in the M31 field depends on $G_{\rm BP} - G_{\rm RP}$ color. We divide the 6689 quasars into 11 bins, with each bin containing at least 500 sources and spanning at least $0.05\,{\rm mag}$ to ensure statistical robustness. Assuming negligible intrinsic PM for extragalactic quasars, we set $\boldsymbol{\mu}^{\rm model} = \boldsymbol{\mu}_{\rm zpt}$ in Eq.~\eqref{eq:pm_model} and apply the MCMC method of Section~\ref{sec:method} to infer the ZPT offset in each bin. As shown in the top panels of Fig.~\ref{fig:qso_zpt}, the binned quasar PMs show no significant color-dependent trend across this color range. We therefore apply the same MCMC method to infer the overall ZPT offset from all 6689 quasars, obtaining $(\mu_{\alpha^*},\mu_{\delta})_{\rm zpt}^{\rm M31} = (-4.08 \pm 1.05,-0.94 \pm 1.09)\,\mu\mathrm{as\,yr}^{-1}$. These uncertainties are much smaller than those in \textit{Gaia} DR3 \citep[e.g.,][]{Salomon2021,Wu2025b}.

A similar procedure is applied to M33 for its ZPT offset. Cross-matching \textit{Gaia}-CRF4 with \citet{Liao2019} within $10^\circ$ of M33's center using a $1\arcsec$ matching radius yields 12,549 quasar candidates. Applying the same astrometric quality cuts leaves 9957 sources, of which 12 match our M33 supergiant catalogs with the same DR4 \texttt{source\_id}. Excluding these overlaps yields a clean sample of 9945 background quasars. 
We divide these quasars into 14 $G_{\rm BP} - G_{\rm RP}$ bins, each containing at least 500 sources and spanning at least $0.05\,{\rm mag}$, and infer the ZPT offset in each bin. As shown in the bottom panels of Fig.~\ref{fig:qso_zpt}, similar to M31, there is no evident color-dependent trend. Applying the MCMC fit to all 9945 quasars yields an overall ZPT offset of $(\mu_{\alpha^*}, \mu_\delta)_{\rm zpt}^{\rm M33} = (-3.47 \pm 1.10, +0.93 \pm 1.08)\,\mu\mathrm{as\,yr}^{-1}$.

Besides color dependence, \citet{Hernandez2026} note that residual spatial variations in the PM ZPT can still be present across the sky in \textit{Gaia} DR4. To examine whether spatial variations affect our adopted $10^\circ$ ZPT, we perform an additional radial test following the concentric-aperture approach of \citet{Salomon2021}, evaluating the quasar ZPT from $R = 3^\circ$ to $10^\circ$ (Appendix~\ref{app:zpt_spatial}). A minimum radius of $3^\circ$ is chosen to ensure that each aperture contains more than 500 sources for statistical robustness. For both M31 and M33, the resulting ZPTs are stable across radius with no evident spatial trend, and the residuals relative to the $10^\circ$ values remain consistent with zero within the formal statistical uncertainties. We therefore retain our $10^\circ$ quasar ZPT determinations and their formal uncertainties without adding an extra spatial systematic term.

\subsection{Proper motion of M31 and M33}\label{subsec:m31_m33_pm}

\begin{deluxetable*}{lcccccc}
\tablecaption{Final systemic PMs and corresponding transverse velocities of M31 and M33 derived from the combined, blue, and red supergiant samples, adopting distances of $784\,\mathrm{kpc}$ for M31 and $840\,\mathrm{kpc}$ for M33.\label{tab:result_M31_M33}}
\tablehead{
\colhead{Sample} &
\colhead{$\mu_{\alpha^*}$} &
\colhead{$\mu_\delta$} &
\colhead{$\mu$} &
\colhead{$V_{\alpha^*}$} &
\colhead{$V_\delta$} &
\colhead{$V_{\rm trans}$} \\
\colhead{} &
\colhead{($\mu\mathrm{as\,yr^{-1}}$)} &
\colhead{($\mu\mathrm{as\,yr^{-1}}$)} &
\colhead{($\mu\mathrm{as\,yr^{-1}}$)} &
\colhead{($\mathrm{km\,s^{-1}}$)} &
\colhead{($\mathrm{km\,s^{-1}}$)} &
\colhead{($\mathrm{km\,s^{-1}}$)}
}
\startdata
\multicolumn{7}{c}{M31 --- Heliocentric frame} \\
\hline
All ($N = 1713$) & $+36.57 \pm 2.15$ & $-24.93 \pm 2.29$ & $44.31 \pm 2.20$ & $+135.9 \pm 8.0$ & $-92.6 \pm 8.5$ & $164.7 \pm 8.2$ \\
Blue ($N = 787$)  & $+34.49 \pm 2.62$ & $-25.29 \pm 2.80$ & $42.84 \pm 2.69$ & $+128.2 \pm 9.8$ & $-94.0 \pm 10.4$ & $159.2 \pm 10.0$ \\
Red ($N = 926$)   & $+39.88 \pm 3.18$ & $-24.42 \pm 3.41$ & $46.91 \pm 3.26$ & $+148.2 \pm 11.8$ & $-90.7 \pm 12.7$ & $174.3 \pm 12.1$ \\
\hline
\multicolumn{7}{c}{M31 --- Galactocentric frame} \\
\hline
All ($N = 1713$) & $+0.19 \pm 2.15$ & $-4.69 \pm 2.29$ & $5.22 \pm 2.10$ & $+0.7 \pm 8.0$ & $-17.4 \pm 8.5$ & $19.4 \pm 7.8$ \\
Blue ($N = 787$)  & $-1.89 \pm 2.62$ & $-5.05 \pm 2.80$ & $6.13 \pm 2.50$ & $-7.0 \pm 9.8$ & $-18.8 \pm 10.4$ & $22.8 \pm 9.3$ \\
Red ($N = 926$)   & $+3.50 \pm 3.18$ & $-4.18 \pm 3.41$ & $6.58 \pm 2.95$ & $+13.0 \pm 11.8$ & $-15.5 \pm 12.7$ & $24.5 \pm 11.0$ \\
\hline\hline
\multicolumn{7}{c}{M33 --- Heliocentric frame} \\
\hline
All ($N = 1292$) & $+58.41 \pm 2.51$ & $+10.34 \pm 2.39$ & $59.38 \pm 2.51$ & $+232.6 \pm 10.0$ & $+41.2 \pm 9.5$ & $236.4 \pm 10.0$ \\
Blue ($N = 625$)  & $+61.51 \pm 3.12$ & $+9.85 \pm 2.96$  & $62.34 \pm 3.10$ & $+244.9 \pm 12.4$ & $+39.2 \pm 11.8$ & $248.2 \pm 12.4$ \\
Red ($N = 667$)   & $+53.94 \pm 3.67$ & $+11.04 \pm 3.51$ & $55.14 \pm 3.60$ & $+214.8 \pm 14.6$ & $+44.0 \pm 14.0$ & $219.5 \pm 14.4$ \\
\hline
\multicolumn{7}{c}{M33 --- Galactocentric frame} \\
\hline
All ($N = 1292$) & $+20.15 \pm 2.51$ & $+41.77 \pm 2.39$ & $46.47 \pm 2.40$ & $+80.2 \pm 10.0$ & $+166.3 \pm 9.5$ & $185.0 \pm 9.6$ \\
Blue ($N = 625$)  & $+23.25 \pm 3.12$ & $+41.28 \pm 2.96$ & $47.46 \pm 2.97$ & $+92.6 \pm 12.4$ & $+164.4 \pm 11.8$ & $189.0 \pm 11.8$ \\
Red ($N = 667$)   & $+15.68 \pm 3.67$ & $+42.47 \pm 3.51$ & $45.34 \pm 3.53$ & $+62.4 \pm 14.6$ & $+169.1 \pm 14.0$ & $180.5 \pm 14.1$ \\
\enddata
\tablecomments{The component uncertainties include the formal PM fit and local quasar zero-point uncertainties added in quadrature. For $\mu$ and $V_{\rm trans}$, we report the mean and standard deviation of 10,000 Monte Carlo realizations, drawing the two PM components independently.}
\end{deluxetable*}

For the combined sample of 1713 M31 supergiants, we correct the systemic PM derived in Section~\ref{subsec:blue_red} for the local ZPT determined in Section~\ref{subsec:zpt}. The resulting heliocentric systemic PM is $(\mu_{\alpha^\ast},\mu_\delta)_{\rm all,corr}^{\rm M31} = (+36.57 \pm 2.15,-24.93 \pm 2.29)\,\mu\mathrm{as\,yr}^{-1}$, where the formal MCMC and ZPT uncertainties are added in quadrature for each component. At the adopted distance of $784\,\mathrm{kpc}$, this corresponds to a heliocentric transverse velocity of $V_{\rm trans,hel}^{\rm M31}=164.7\pm8.2\,\mathrm{km\,s}^{-1}$. Table~\ref{tab:result_M31_M33} summarizes the results for the combined, blue, and red samples, respectively. As a consistency check, panel (b) of Fig.~\ref{fig:sample} shows the inverse-variance-weighted mean observed PMs in six azimuthal sectors after subtraction of the systemic PM, with the same ZPT correction applied to both. The residual PM vectors in all six sectors closely trace the counterclockwise rotation of the M31 disk on the sky, in good agreement with the predictions of our tilted-disk model, lending further support to the measured systemic PM.

\begin{figure*}[t!]
  \centering
  \includegraphics[width=0.8\textwidth]{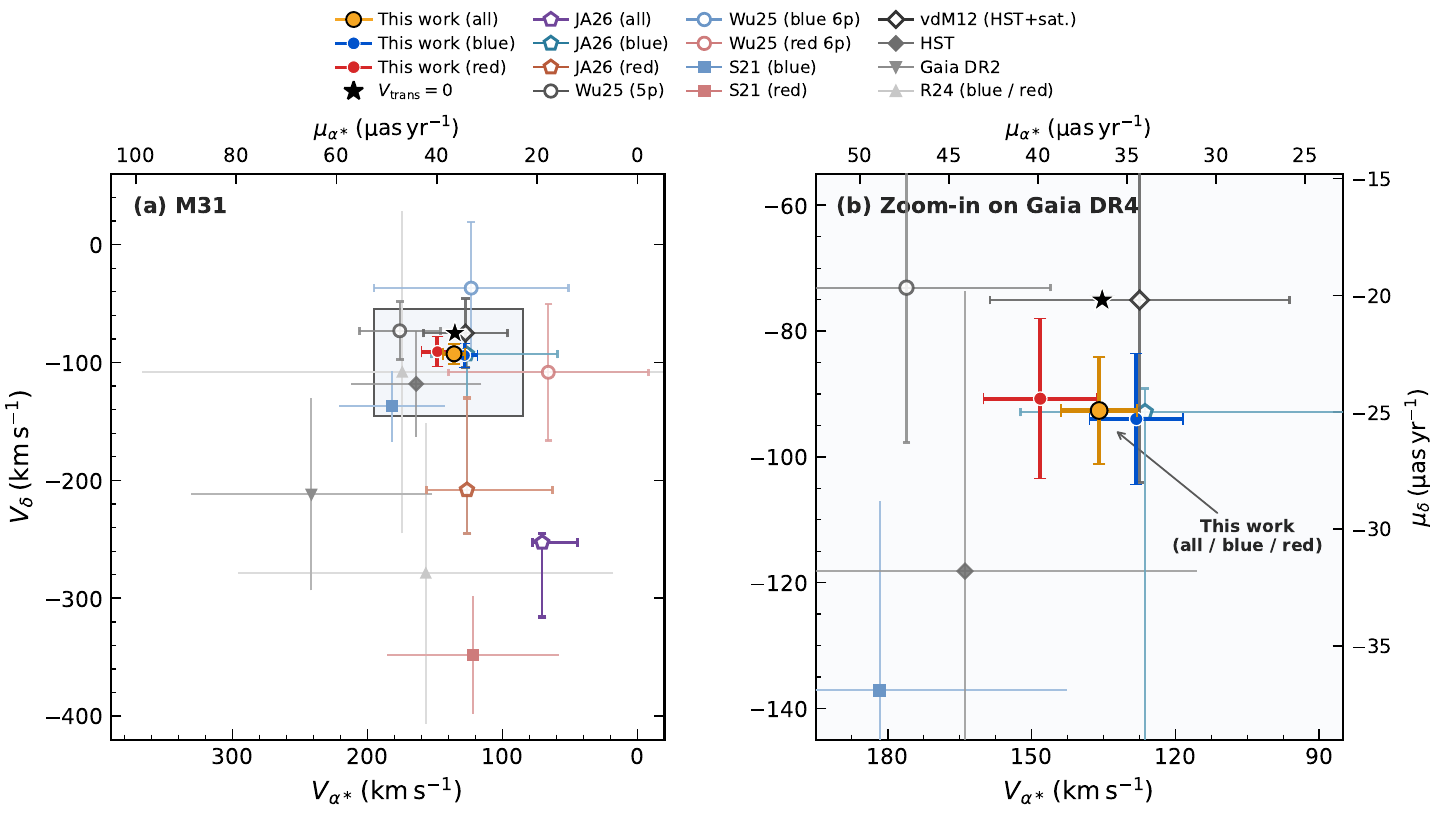}\\[0.4em]
  \includegraphics[width=0.8\textwidth]{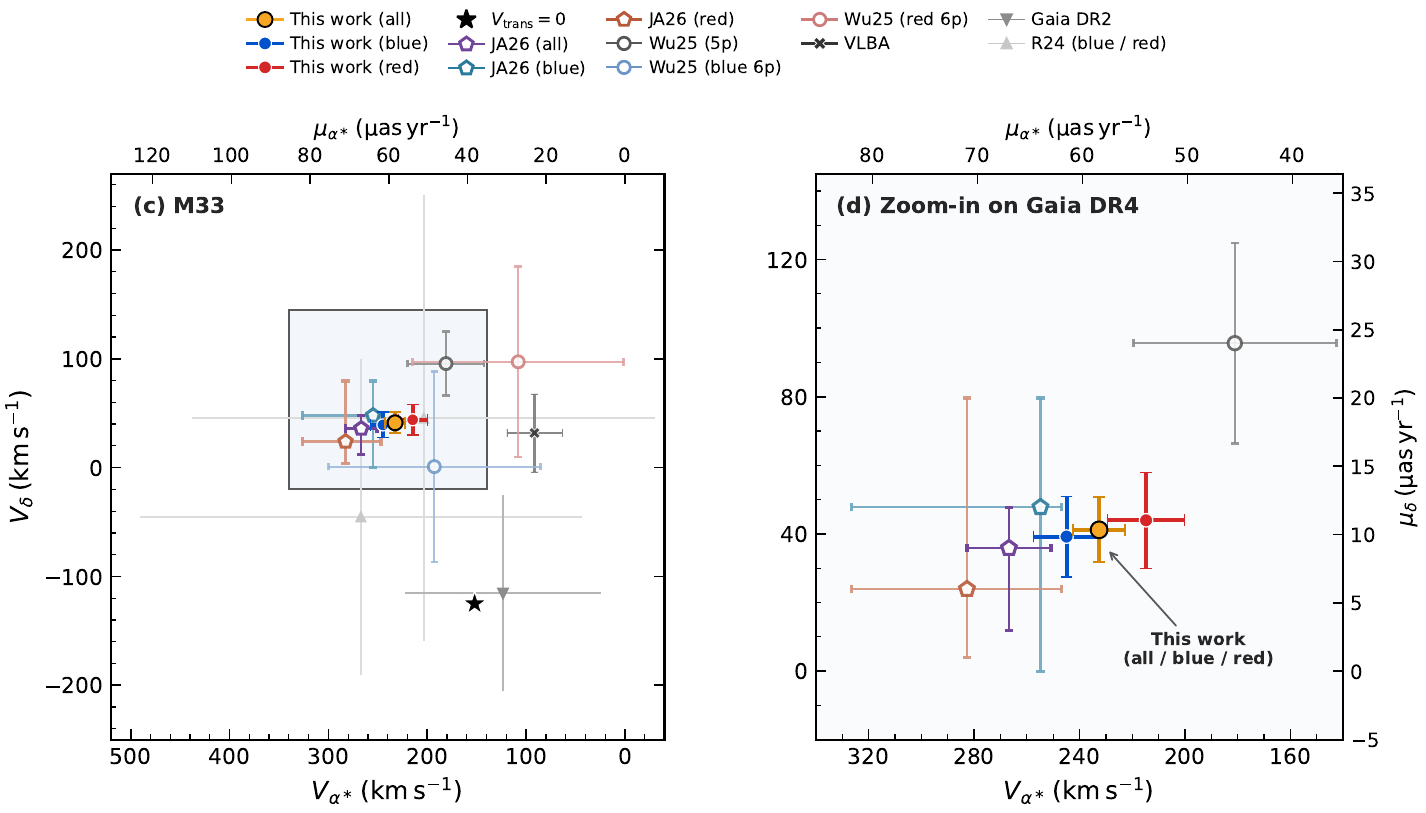}
  \caption{Comparison of our \textit{Gaia} DR4 systemic PM measurements of M31 (top panels~a and b) and M33 (bottom panels~c and d) with previous measurements in the heliocentric frame. The PMs are converted into transverse velocities assuming distances of $784\,\mathrm{kpc}$ for M31 \citep{Stanek1998} and $840\,\mathrm{kpc}$ for M33 \citep{Galleti2004distance,Breuval2023}. Panels~(a) and (c) show the full comparison, while panels~(b) and (d) provide zoom-in views of the shaded rectangular regions in panels~(a) and (c), respectively. The black star marks zero Galactocentric transverse velocity ($V_{\rm trans}=0$), corresponding to the adopted solar reflex motion. The orange, blue, and red filled circles represent our final DR4 measurements derived from the combined, blue, and red samples, respectively. For both galaxies, previous measurements include the \textit{Gaia} DR4 all, blue and red results of \citet[][JA26; open pentagons]{JimenezArranz2026}, the \textit{Gaia} DR3 5p, blue 6p, and red 6p results of \citet[][Wu25; open circles]{Wu2025b}, the \textit{Gaia} DR2 results \citep[downward-pointing triangles]{vdm2019}, and the \textit{Gaia} DR3 blue and red results of \citet[][R24; upward-pointing triangles]{Rusterucci2024}. For M31, we additionally show the \textit{Gaia} EDR3 blue and red results of \citet[][S21; filled squares]{Salomon2021}, the direct HST measurement \citep[filled diamond]{Sohn2012,vdm2012a}, and the combined estimate based on HST measurements and satellite kinematics \citep[vdM12; open diamond]{vdm2012a}. For M33, we additionally show the VLBA water-maser measurement of \citet[][cross]{Brunthaler2005}.}
  \label{fig:m31_m33_pm}
\end{figure*}

Panels (a) and (b) of Fig.~\ref{fig:m31_m33_pm} compare our M31 systemic PM measurements with previous determinations in the heliocentric frame, with panel~(b) providing a zoomed-in view around our \textit{Gaia} DR4 results. Our measurements based on the combined, blue, and red samples agree well with the direct HST measurement \citep{Sohn2012,vdm2012a}, the combined estimate based on HST measurements and satellite kinematics \citep{vdm2012a}, and the \textit{Gaia} DR3 5p result of \citet{Wu2025b}, while achieving a factor of three to four improvement in precision over the previous \textit{Gaia} DR3 and HST measurements. Our uncertainties are also substantially smaller and more symmetric than those reported by \citetalias{JimenezArranz2026}, likely because their joint fitting of five kinematic parameters introduces additional parameter degeneracies, as discussed in Section~\ref{sec:method}. Our measurement agrees closely with their blue-sample estimate of $(+34^{+7}_{-18}, -25^{+1}_{-41})\,\mu\mathrm{as\,yr}^{-1}$, whereas their red-sample estimate of $(+34^{+8}_{-17}, -56^{+21}_{-10})\,\mu\mathrm{as\,yr}^{-1}$ and full-sample estimate of $(+19^{+2+1}_{-7-2}, -68^{+2+5}_{-17-4})\,\mu\mathrm{as\,yr}^{-1}$ exhibit substantially more negative $\mu_\delta$ values, with the full sample also shifted toward lower $\mu_{\alpha^*}$.

To investigate the origin of these offsets, we examine both our full M31 parent sample within the disk ellipse (without any CMD selection) and the subsamples defined by the blue and red CMD selection boxes of \citetalias{JimenezArranz2026} (panel (a) of Fig.~\ref{fig:ja26_diag}). After correcting for the predicted contribution from M31 disk rotation and the local PM ZPT, but without applying any additional cleaning criteria, we obtain median $\mu_\delta$ values of $-25.5 \pm 4.4$, $-48.6 \pm 8.1$, and $-41.4 \pm 3.7\,\mu\mathrm{as\,yr}^{-1}$ for the blue, red, and full parent samples, respectively. Both the red and full parent samples thus exhibit negative $\mu_\delta$ offsets relative to the blue sample, broadly reproducing the trends reported by \citetalias{JimenezArranz2026}, although the offset for our full parent sample is less pronounced than that reported in their study.

As shown in panel (b) of Fig.~\ref{fig:ja26_diag}, both the full parent sample and the red-box sample exhibit a pronounced excess in the negative tail of the $\mu_\delta$ distribution. For example, of the 9440 stars in the full parent sample, 1228 (13.0\%) have corrected $\mu_\delta$ values (after subtracting the predicted M31 disk rotation and the PM ZPT) below $-1\,\mathrm{mas\,yr}^{-1}$, compared with 707 (7.5\%) above $+1\,\mathrm{mas\,yr}^{-1}$. In the red box (2124 stars), the corresponding fractions are 9.5\% (202 stars) and 2.7\% (58 stars). At the distance of M31, a PM of $1\,\mathrm{mas\,yr}^{-1}$ corresponds to a transverse velocity of approximately $3700\,\mathrm{km\,s}^{-1}$ in the declination direction alone, far exceeding the velocities expected for bound M31 disk stars. By contrast, the blue box (2842 stars) exhibits a nearly symmetric distribution, with 2.2\% (63 stars) below $-1\,\mathrm{mas\,yr}^{-1}$ and 2.5\% (71 stars) above $+1\,\mathrm{mas\,yr}^{-1}$. 
This is consistent with the fact that the red CMD selection box and the intermediate-color region ($0.6 < G_{\rm BP}-G_{\rm RP} < 1.3$) of the full parent sample overlap the locus of foreground Galactic dwarfs \citep[e.g.,][]{Drout2009,Massey2021,Wu2025a}, whereas the blue box is much less susceptible to contamination by such stars.

To quantify the impact of foreground contamination on the inferred systemic PMs, we sequentially apply the two foreground-rejection criteria described in Section~2 and examine the resulting medians for the full parent sample and the blue and red CMD boxes (panels (c) and (d) of Fig.~\ref{fig:ja26_diag}). In declination (panel (d)), applying the parallax cut alone shifts the median $\mu_\delta$ from $-41.4 \pm 3.7$ to $-35.7 \pm 3.0\,\mu\mathrm{as\,yr}^{-1}$ for the full parent sample and from $-48.6 \pm 8.1$ to $-36.4 \pm 7.9\,\mu\mathrm{as\,yr}^{-1}$ for the red box. Applying the iterative PM cut independently to each sample further shifts the medians to $-23.4 \pm 3.1\,\mu\mathrm{as\,yr}^{-1}$ (full parent) and $-21.9 \pm 6.2\,\mu\mathrm{as\,yr}^{-1}$ (red box), without imposing any additional astrometric quality or magnitude cuts, while the blue-box median remains nearly unchanged (from $-25.5 \pm 4.4$ to $-27.0 \pm 4.5\,\mu\mathrm{as\,yr}^{-1}$). All three independently cleaned samples converge to mutually consistent $\mu_\delta$ values, suggesting that MW foreground contamination is the primary driver of the negative $\mu_\delta$ offsets reported in \citetalias{JimenezArranz2026}. By contrast, the median $\mu_{\alpha^*}$ values of all three samples remain comparatively stable throughout foreground removal (panel (c) of Fig.~\ref{fig:ja26_diag}).

The kinematics of the MW disk naturally explain why foreground contamination introduces a stronger bias in declination than in right ascension. Along the line of sight toward M31 ($l = 121\fdg2$, $b = -21\fdg6$), a simple Galactic disk rotation model predicts predominantly negative heliocentric $\mu_\delta$ over a wide range of distances, whereas $\mu_{\alpha^*}$ changes sign with distance. Consequently, foreground stars at different distances preferentially populate the negative tail of the $\mu_\delta$ distribution, while their contributions to $\mu_{\alpha^*}$ tend to partially cancel. Indeed, for the red-box sample, whose CMD region overlaps primarily with nearby late-type Galactic dwarfs, foreground rejection shifts the median $\mu_{\alpha^*}$ by only $+4.2\,\mu\mathrm{as\,yr}^{-1}$, compared with $+26.7\,\mu\mathrm{as\,yr}^{-1}$ in $\mu_\delta$. This also helps explain why our uncleaned full parent sample exhibits a less pronounced negative $\mu_\delta$ offset, and no significant $\mu_{\alpha^*}$ shift, compared with the full sample of \citetalias{JimenezArranz2026}. Because our parent catalog was constructed primarily to select blue and red supergiant candidates, stars in the intermediate-color region ($0.6 < G_{\rm BP}-G_{\rm RP} < 1.3$), where foreground Galactic dwarfs are particularly abundant, account for only 8.7\% of the sample. Despite its small fraction, this intermediate-color subset exhibits the strongest foreground bias in our parent catalog, with a median of $(\mu_{\alpha^*}, \mu_\delta) = (+20.8 \pm 11.2, -107.8 \pm 35.2)\,\mu\mathrm{as\,yr}^{-1}$ before foreground rejection. The broader CMD coverage of the neural-network-selected full sample of \citetalias{JimenezArranz2026} may therefore allow substantially greater foreground contamination, particularly in the intermediate-color region, potentially explaining both the larger negative offset in $\mu_\delta$ and the smaller negative offset in $\mu_{\alpha^*}$ reported for their full sample. These interpretations are further supported by the line-of-sight velocity analysis of \citetalias{JimenezArranz2026}, which suggests a MW foreground contamination fraction of up to $\sim 15\%$ in their neural-network-selected M31 sample.

To transform the systemic PM of M31 into the Galactocentric rest frame, we follow \citet{Wu2025b} and adopt a solar peculiar motion of $(U_\odot,V_\odot,W_\odot)=(7.01,10.13,4.95)\,\mathrm{km\,s}^{-1}$ \citep{Huang2015} and a circular speed at the solar position of $V_c(R_0)=234.04\,\mathrm{km\,s}^{-1}$ \citep{Zhou2023}. At the adopted distance of M31 ($D=784\,\mathrm{kpc}$), the solar reflex motion corresponds to $(\mu_{\alpha^*},\mu_\delta)_{\odot}^{\rm M31} =(+36.38,-20.24)\,\mu\mathrm{as\,yr}^{-1}$, as indicated by the black star in panels (a) and (b) of Fig.~\ref{fig:m31_m33_pm}. After subtracting the solar reflex motion, we obtain a Galactocentric systemic PM of $(\mu_{\alpha^*},\mu_\delta)_{\rm all,Gal}^{\rm M31} =(+0.19\pm2.15,-4.69\pm2.29)\,\mu\mathrm{as\,yr}^{-1}$ for the combined sample. This corresponds to velocity components of $(V_{\alpha^*},V_\delta)_{\rm all,Gal}^{\rm M31} =(+0.7\pm8.0,-17.4\pm8.5)\,\mathrm{km\,s}^{-1}$ and a total Galactocentric transverse velocity of $V_{\rm trans,Gal}^{\rm M31}=19.4\pm7.8\,\mathrm{km\,s}^{-1}$. These results are summarized in Table~\ref{tab:result_M31_M33}. The remarkably small transverse velocity provides further evidence that M31 is approaching the MW on a nearly radial orbit.

For the combined sample of 1292 M33 supergiants, we correct the systemic PM derived in Section~\ref{subsec:blue_red} for the local ZPT determined in Section~\ref{subsec:zpt}. The resulting heliocentric systemic PM is $(\mu_{\alpha^*},\mu_\delta)_{\rm all,corr}^{\rm M33} = (+58.41\pm2.51,+10.34\pm2.39)\,\mu\mathrm{as\,yr}^{-1}$. At the adopted distance of $840\,\mathrm{kpc}$, this corresponds to a heliocentric transverse velocity of $V_{\rm trans,hel}^{\rm M33}=236.4\pm10.0\,\mathrm{km\,s}^{-1}$. Table~\ref{tab:result_M31_M33} summarizes the results for the combined, blue, and red samples. As for M31, panel~(d) of Fig.~\ref{fig:sample} shows the inverse-variance-weighted mean observed PMs in four azimuthal sectors after subtraction of the systemic PM, with the same ZPT correction applied to both. The residual PM vectors in all four sectors closely trace the clockwise rotation of the M33 disk on the sky, in good agreement with the predictions of our tilted-disk model, further supporting our measured systemic PM.

Panels (c) and (d) of Fig.~\ref{fig:m31_m33_pm} compare our M33 systemic PM measurements with previous determinations in the heliocentric frame, with panel~(d) providing a zoomed-in view around our \textit{Gaia} DR4 results. Our combined DR4 measurement agrees well with the \textit{Gaia} DR3 5p result of \citet{Wu2025b}, while achieving more than a factor of three improvement in precision. It is also consistent with previous \textit{Gaia} DR2 \citep{vdm2019} and DR3 \citep{Rusterucci2024} determinations. Our measurements broadly agree with the DR4 results of \citetalias{JimenezArranz2026}, with neither study finding a statistically significant difference between the blue and red samples. The higher absolute Galactic latitude ($b=-31\fdg3$) and smaller angular extent of M33 compared with M31 may reduce the impact of MW foreground contamination on its member selection.

Compared with the VLBA water-maser measurement \citep{Brunthaler2005}, our combined \textit{Gaia} DR4 measurement agrees closely in $\mu_\delta$ (within $0.3\sigma$) but yields a substantially more positive $\mu_{\alpha^*}$, with a discrepancy of $4.8\sigma$. This discrepancy was already apparent in previous \textit{Gaia} DR3 measurements \citep{Rusterucci2024,Wu2025b} and is also evident in the independent DR4 analysis of \citetalias{JimenezArranz2026}. For comparison, we also calculate the inverse-variance-weighted mean of our \textit{Gaia} DR4 and VLBA measurements, obtaining $(\mu_{\alpha^*},\mu_\delta)_{\rm DR4+VLBA,hel}^{\rm M33} = (+54.39\pm2.36,+10.19\pm2.31)\,\mu\mathrm{as\,yr}^{-1}$ in the heliocentric frame.

Adopting the same solar motion parameters as for M31, the solar reflex motion at the adopted distance of M33 ($D=840\,\mathrm{kpc}$) corresponds to $(\mu_{\alpha^*},\mu_\delta)_{\odot}^{\rm M33} = (+38.26,-31.43)\,\mu\mathrm{as\,yr}^{-1}$, as indicated by the black star in panel (c) of Fig.~\ref{fig:m31_m33_pm}. After subtracting the solar reflex motion, we obtain a Galactocentric systemic PM of $(\mu_{\alpha^*},\mu_\delta)_{\rm all,Gal}^{\rm M33}= (+20.15\pm2.51,+41.77\pm2.39)\,\mu\mathrm{as\,yr}^{-1}$ for the combined sample. This corresponds to velocity components of $(V_{\alpha^*},V_\delta)_{\rm all,Gal}^{\rm M33} = (+80.2\pm10.0,+166.3\pm9.5)\,\mathrm{km\,s}^{-1}$ and a Galactocentric transverse velocity of $V_{\rm trans,Gal}^{\rm M33}=185.0\pm9.6\,\mathrm{km\,s}^{-1}$, as summarized in Table~\ref{tab:result_M31_M33}. Using our \textit{Gaia} DR4 systemic PMs for both galaxies, we derive a radial velocity of $V_{\rm rad,DR4}=-79.1\pm12.2\,\mathrm{km\,s}^{-1}$ and a transverse velocity of $V_{\rm trans,DR4}=211.2\pm11.1\,\mathrm{km\,s}^{-1}$ for M33 relative to M31.

Applying the same solar reflex correction to the weighted DR4+VLBA measurement yields a Galactocentric systemic PM of $(\mu_{\alpha^*},\mu_\delta)_{\rm DR4+VLBA,Gal}^{\rm M33} = (+16.13\pm2.36,+41.62\pm2.31)\,\mu\mathrm{as\,yr}^{-1}$. The corresponding velocity components are $(V_{\alpha^*},V_\delta)_{\rm DR4+VLBA,Gal}^{\rm M33}= (+64.2\pm9.4,+165.7\pm9.2)\,\mathrm{km\,s}^{-1}$, yielding a Galactocentric transverse velocity of $V_{\rm trans,DR4+VLBA,Gal}^{\rm M33}=178.1\pm9.2\,\mathrm{km\,s}^{-1}$. Using this combined measurement for M33 and retaining our DR4 systemic PM for M31, we obtain relative radial and transverse velocities of $V_{\rm rad,DR4+VLBA}=-88.3\pm11.9\,\mathrm{km\,s}^{-1}$ and $V_{\rm trans,DR4+VLBA}=202.6\pm10.5\,\mathrm{km\,s}^{-1}$, respectively. Irrespective of whether the VLBA measurement is included, the relative motion of M33 with respect to M31 is clearly dominated by its transverse component.

\subsection{Updated constraints on the Milky Way--M31 merger probability}\label{subsec:merger}

To assess how the updated systemic PMs affect the predicted probability and timing of a MW--M31 merger, we follow \citet{Wu2026} and integrate the orbits of the MW, M31, M33, and the LMC using the semi-analytic four-body model of \citet{Sawala2025}, which includes their mutual gravitational attraction and dynamical friction. We update the heliocentric PM inputs using the measurements in Section~\ref{subsec:m31_m33_pm}. For M31, we adopt $(\mu_{\alpha^\ast},\mu_\delta)_{\rm M31}=(+36.57\pm2.15,-24.93\pm2.29) \,\mu\mathrm{as\,yr}^{-1}$ from the full \textit{Gaia} DR4 supergiant sample. For M33, we adopt the weighted DR4+VLBA result of $(\mu_{\alpha^\ast},\mu_\delta)_{\rm M33}=(+54.39\pm2.36,+10.19\pm2.31)\,\mu\mathrm{as\,yr}^{-1}$.
We retain the remaining fiducial priors of \citet{Wu2026} and draw 10,000 sets of initial conditions from Gaussian distributions truncated at $\pm2\sigma$ for each parameter. We evolve each realization for 10~Gyr and record a MW--M31 merger when the separation between the two galaxy centers first falls below 20~kpc. 

\begin{figure*}[t!]
  \centering
  \includegraphics[height=0.28\textheight]{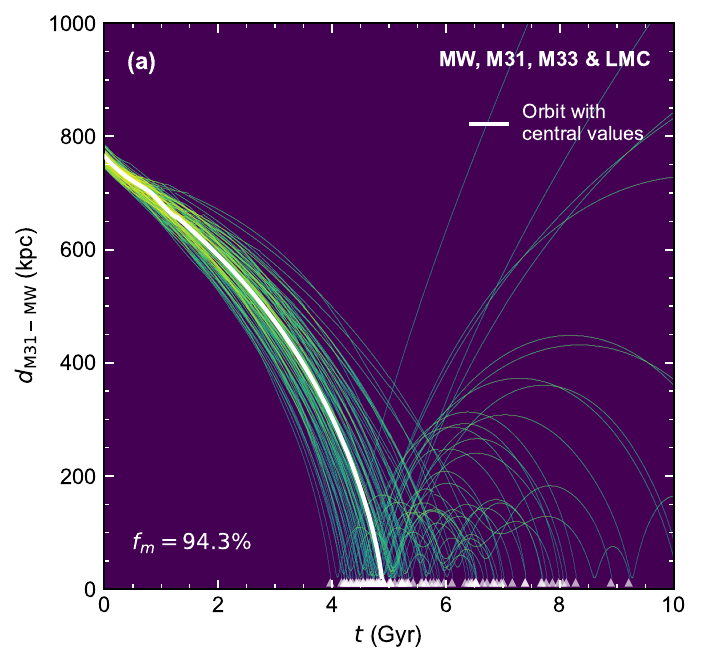}
  \includegraphics[height=0.28\textheight]{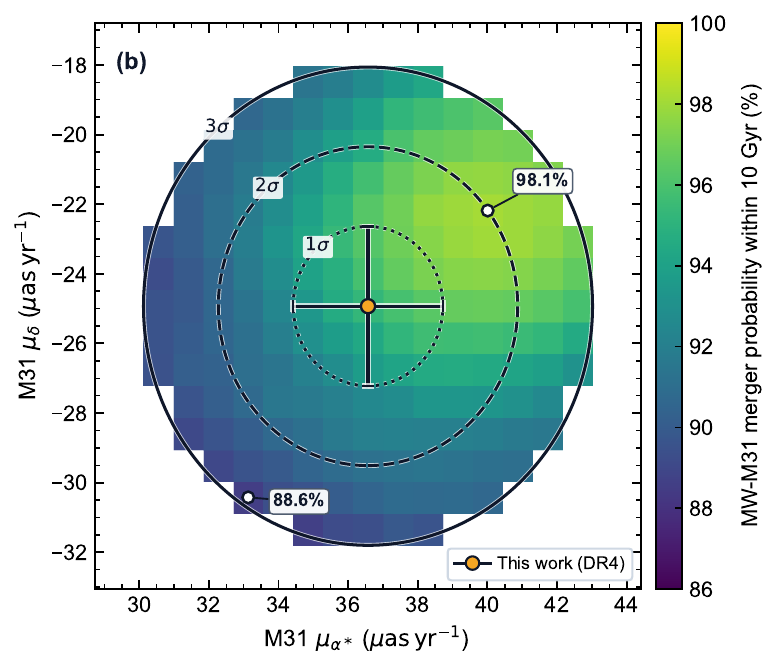}
  \caption{Predicted MW--M31 orbital evolution in the four-body model of \citet{Sawala2025} and \citet{Wu2026}, using the final \textit{Gaia} DR4 PMs for M31 and M33. Panel~(a) shows the time evolution of the 3D separation between the MW and M31, displaying 100 representative tracks randomly drawn from the 10,000 MC realizations. The MW--M31 merger fraction within $10\,\mathrm{Gyr}$, $f_m$, computed from all 10,000 realizations, is indicated in the bottom-left corner. White triangles along the bottom mark the corresponding merger times, and the white curve shows the evolution integrated using the central values of the fiducial priors for all 20 observables. Panel~(b) shows how the 10~Gyr merger probability varies with M31's heliocentric PM. Each colored cell gives the merger fraction from 10,000 realizations with M31's PM sampled uniformly within that cell. The orange filled circle with error bars marks our \textit{Gaia} DR4 M31 measurement and its $1\sigma$ uncertainties, while the dotted, dashed, and solid contours denote the $1\sigma$, $2\sigma$, and $3\sigma$ ellipses, respectively. White circles mark the cells with the lowest ($88.6\%$) and highest ($98.1\%$) merger probabilities across the $3\sigma$ region.}
  \label{fig:LG_fate}
\end{figure*}

With the updated PMs from \textit{Gaia} DR4, the MW and M31 merge within 10~Gyr in 9431 of the 10,000 realizations, as shown in panel~(a) of Fig.~\ref{fig:LG_fate}, giving a merger probability of $94.3\%$, up from $90.1\%$ in the fiducial model of \citet{Wu2026}. Among the realizations that merge within 10~Gyr, the median merger time is $5.1^{+1.8}_{-0.6}\,\mathrm{Gyr}$, about $1.4\,\mathrm{Gyr}$ earlier than the result in \citet{Wu2026}. This earlier merger time is consistent with the lower Galactocentric transverse velocity inferred for M31, which implies a more nearly radial approach to the MW.

To quantify how the predicted probability of a MW--M31 merger within 10~Gyr varies with M31's PM, we construct a uniform $25\times25$ grid covering approximately $\pm5\sigma$ around our \textit{Gaia} DR4 measurement in each PM component, giving a cell width of about $0.4\sigma$, namely $0.86\,\mu\mathrm{as\,yr}^{-1}$ in $\mu_{\alpha^\ast}$ and $0.92\,\mu\mathrm{as\,yr}^{-1}$ in $\mu_\delta$. Within each cell, we sample M31's PM uniformly while reusing the same 10,000 fiducial samples of the remaining model parameters drawn from their $\pm2\sigma$ truncated Gaussian priors, and compute the merger probability as the fraction of realizations in which the MW and M31 merge within 10~Gyr. As shown in Fig.~\ref{fig:LG_fate}(b), this probability ranges from $90.7\%$ to $98.1\%$ across the 78 cells centered within the $2\sigma$ ellipse, a spread of 7.4 percentage points. Extending the region to the $3\sigma$ ellipse lowers the minimum to $88.6\%$, while the maximum remains $98.1\%$. 

\section{Summary}\label{sec:summary}
In this work, we measure the systemic PMs of M31 and M33 using \textit{Gaia} DR4 astrometry of disk supergiant stars. We compile supergiant candidates following the same procedure as \citet{Wu2025b} and apply astrometric and photometric cuts to select stars with reliable PMs and reduce MW foreground contamination. Our final samples contain 1713 supergiants in M31 (787 blue and 926 red) and 1292 in M33 (625 blue and 667 red).

After subtracting the predicted disk rotation for each star, we fit the systemic PM for the blue and red supergiant samples separately. The two samples yield consistent systemic PMs in both galaxies. In particular, we find no evidence for the blue--red PM offset in M31 previously reported in \textit{Gaia} DR3 and attributed primarily to systematic differences between the 5p and 6p astrometric solutions by \citet{Wu2025b}. In DR4, individual photometric effective wavenumbers are available for nearly all of our tracers and are used to correct for color-dependent shifts in their measured image positions \citep{Hernandez2026}. This may help explain why the blue and red supergiants yield consistent systemic PMs with the unified 6p astrometric solutions in \textit{Gaia} DR4. 
To investigate the origin of the negative $\mu_\delta$ offsets in the M31 red and full samples reported by \citetalias{JimenezArranz2026}, we test both our full M31 parent catalog and the subsets within their blue and red CMD selection boxes. We find that foreground-star removal shifts the median $\mu_\delta$ of both the red-box and full parent samples toward less negative values, bringing both into agreement with that of the blue sample. This suggests that residual contamination by MW foreground disk stars, which can readily enter both the red and intermediate-color regions of the CMD, accounts for much of the negative $\mu_\delta$ offsets reported for their red and full M31 samples relative to their blue sample.

Given the agreement between the systemic PMs derived from the blue and red samples in this work, we combine the two subsamples for each galaxy and apply a local PM zero-point correction determined from background quasars. For M31, we obtain a heliocentric systemic PM of $(\mu_{\alpha^\ast},\mu_\delta) = (+36.57\pm2.15,-24.93\pm2.29)\,\mu\mathrm{as\,yr}^{-1}$. This measurement agrees with the HST determination \citep{Sohn2012,vdm2012a} and the \textit{Gaia} DR3 5p result of \citet{Wu2025b}, with precision improved by a factor of about three to four. After correcting for solar reflex motion, we derive a Galactocentric transverse velocity of $V_{\rm trans}=19.4\pm7.8\,\mathrm{km\,s}^{-1}$ for M31, supporting a nearly radial approach toward the MW.

For M33, we obtain a heliocentric systemic PM of $(\mu_{\alpha^\ast},\mu_\delta) =(+58.41\pm2.51,+10.34\pm2.39)\,\mu\mathrm{as\,yr}^{-1}$ from the combined sample. This result agrees with previous \textit{Gaia} DR3 results \citep{Rusterucci2024,Wu2025b} and both subsamples of \citetalias{JimenezArranz2026}, while showing a larger $\mu_{\alpha^*}$ than the VLBA result \citep{Brunthaler2005}. After correcting for solar reflex motion, M33 has a Galactocentric transverse velocity of $V_{\rm trans} = 185.0 \pm 9.6\,\mathrm{km\,s}^{-1}$ and a transverse-dominated motion relative to M31.

Finally, we reassess the MW--M31 merger probability using our new PMs, following the four-body model of \citet{Sawala2025} and \citet{Wu2026}. The derived MW--M31 merger probability within 10~Gyr is $94.3\%$, with a median merger time of $5.1^{+1.8}_{-0.6}\,\mathrm{Gyr}$ among the merging realizations. Additionally, across M31's $3\sigma$ PM uncertainty range, the 10~Gyr merger probability spans $88.6\%$ to $98.1\%$, placing a future MW--M31 merger on a substantially firmer footing.

\section*{acknowledgments}
This work acknowledges the supports from National Key R\&D Programme of China (Grant Nos. 2025YFF0510603 and 2024YFA1611903) and the National Science Foundation of China (NSFC Grant No. 12422303) and the Fundamental Research Funds for the Central Universities (Grant Nos. 118900M122, E5EQ3301X2 and E4EQ3301X2).

This work has made use of data from the European Space Agency (ESA) mission {\it Gaia} (\url{https://www.cosmos.esa.int/gaia}), processed by the {\it Gaia} Data Processing and Analysis Consortium (DPAC, \url{https://www.cosmos.esa.int/web/gaia/dpac/consortium}). Funding for the DPAC has been provided by national institutions, in particular the institutions participating in the {\it Gaia} Multilateral Agreement.

\newpage

\appendix

\section{Spatial Stability of the Proper Motion Zero-point}\label{app:zpt_spatial}

Following \citet{Salomon2021}, we test how the inferred PM zero-point changes as we increase the aperture radius around each galaxy.
Using the cleaned quasar samples and the two-dimensional Gaussian MCMC fit described in Section~\ref{subsec:zpt}, we measure the zero-point in concentric apertures from $3^\circ$ to $10^\circ$ in steps of $1^\circ$. The smallest aperture contains 561 quasars around M31 and 887 around M33. For each PM component, Fig.~\ref{fig:zpt_spatial} shows the difference between the zero-point measured within radius $R$ and the adopted $10^\circ$ value.

For both galaxies, the residuals show no systematic trend with radius and are consistent with zero within the formal statistical uncertainties. Across the eight apertures, the means and standard deviations of the residuals are $+0.68 \pm 1.11\,\mu\mathrm{as\,yr}^{-1}$ in $\mu_{\alpha^\ast}$ and $-0.11 \pm 1.25\,\mu\mathrm{as\,yr}^{-1}$ in $\mu_\delta$ for M31, and $-1.06 \pm 1.00\,\mu\mathrm{as\,yr}^{-1}$ in $\mu_{\alpha^\ast}$ and $-1.19 \pm 1.66\,\mu\mathrm{as\,yr}^{-1}$ in $\mu_\delta$ for M33. Overall, we find no significant spatial variation in the zero-point and therefore retain the $10^\circ$ zero-points and their formal uncertainties without an additional term.

\renewcommand{\thefigure}{A\arabic{figure}}
\setcounter{figure}{0}
\begin{figure*}[b!]
    \centering
    \includegraphics[width=0.85\textwidth]{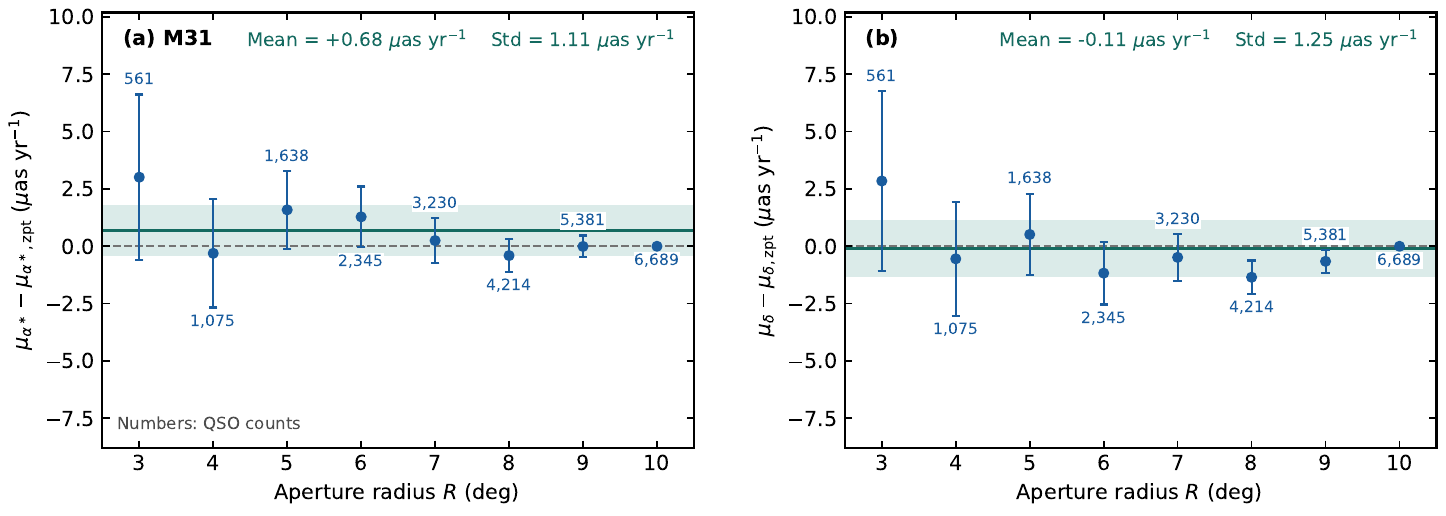}\\[0.6em]
    \includegraphics[width=0.85\textwidth]{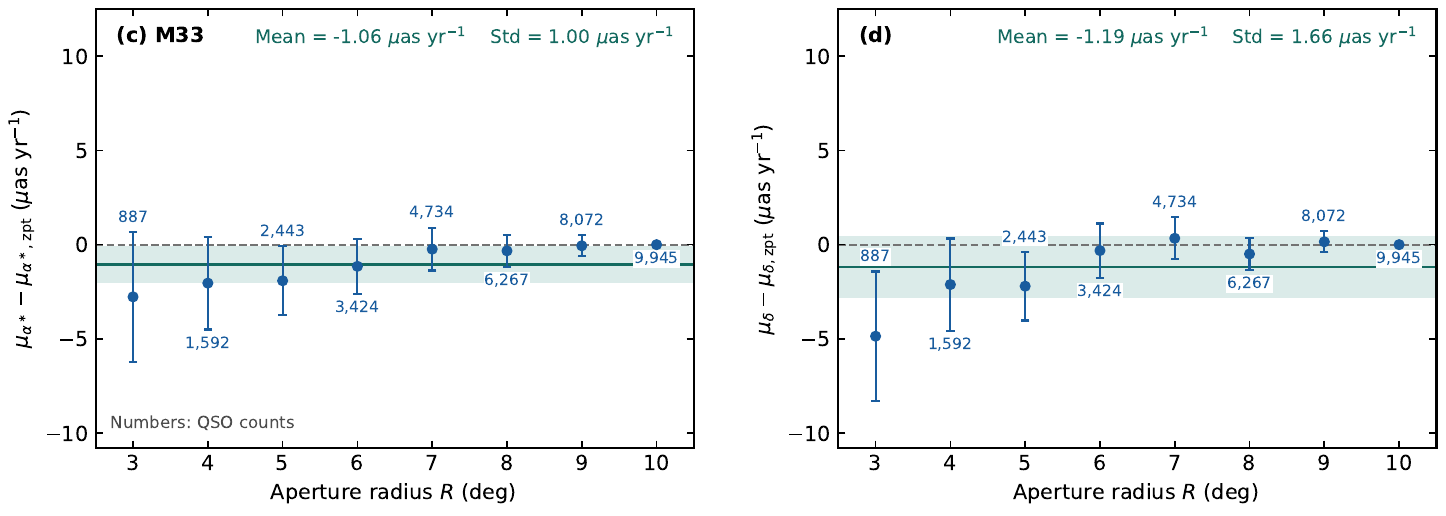}
    \caption{Spatial stability of the background quasar PM zero-point around M31 in panels~(a) and (b) and M33 in panels~(c) and (d). Blue circles show the differences between the zero-point derived within each concentric circular aperture of radius $R = 3^\circ$--$10^\circ$ and the adopted $10^\circ$ zero-point $\mu_{\rm zpt}$ in $\mu_{\alpha^\ast}$ (left panels) and $\mu_\delta$ (right panels). Error bars represent the formal $1\sigma$ uncertainties on the residuals. Numbers beside each point indicate the cumulative quasar count inside that aperture. Horizontal gray dashed lines mark zero residual, and the green solid lines and shaded bands show the mean and standard deviation of the eight data points, with values printed in the upper right of each panel.}
    \label{fig:zpt_spatial}
\end{figure*}

\clearpage
\section{Diagnostic Test of the M31 $\mu_\delta$ Offsets}\label{app:ja26_diag}

Here we present Fig.~\ref{fig:ja26_diag}, showing the diagnostic test described in Section~\ref{subsec:m31_m33_pm} for the origin of the systemic PM offsets, particularly in $\mu_\delta$, seen in the M31 red and full samples of \citetalias{JimenezArranz2026}. This test indicates that residual MW foreground disk contamination can largely account for the negative $\mu_\delta$ offsets relative to the blue sample.

\renewcommand{\thefigure}{B\arabic{figure}}
\setcounter{figure}{0}
\begin{figure*}[htbp!]
  \centering
  \includegraphics[width=0.95\textwidth]{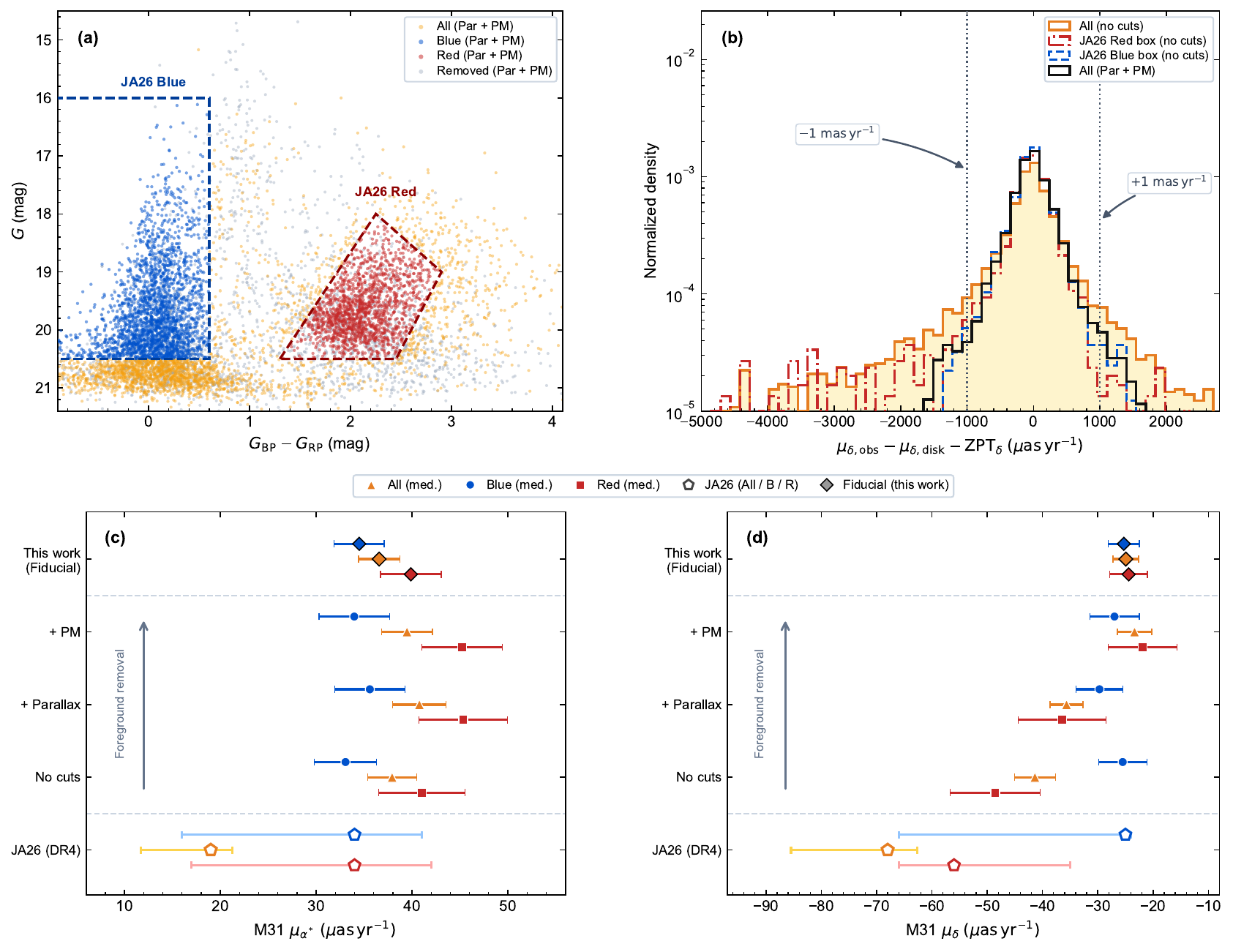}
    \caption{Diagnostic test of the M31 systemic PM offsets reported by \citetalias{JimenezArranz2026}, based on our M31 parent catalog within the disk ellipse. Panel~(a) shows the color--magnitude diagram of the parent sample together with the \citetalias{JimenezArranz2026} blue and red CMD selection boxes (dashed outlines). Blue and red points mark stars retained after the parallax cut and the iterative PM cut applied separately within the blue and red boxes, respectively. Orange points mark the retained stars in the full parent sample outside the two boxes, and gray points mark the removed stars. Panel~(b) shows the normalized distributions of $\mu_\delta$ after subtracting the predicted disk rotation and the local zero-point offset. The shaded orange, dash-dotted red, and dashed blue histograms show the full parent sample, red box, and blue box before foreground rejection, respectively, while the solid black histogram shows the full parent sample after both the parallax and PM cuts. Vertical dotted lines and arrows indicate $\pm 1\,\mathrm{mas\,yr}^{-1}$ for reference. Panels~(c) and (d) show the median corrected $\mu_{\alpha^*}$ and $\mu_\delta$, respectively, for the full parent sample (filled orange triangles), blue box (filled blue circles), and red box (filled red squares) before either cut, after the parallax cut, and after both cuts. Error bars on the medians give the standard deviation of 500 bootstrap resamples. Open pentagons at the bottom show the \citetalias{JimenezArranz2026} systemic PM measurements for their full, blue, and red samples. Filled diamonds at the top show our fiducial zero-point-corrected measurements for the combined, blue, and red supergiant samples, respectively.}\label{fig:ja26_diag}
\end{figure*}

\newpage
\clearpage
\bibliography{ref}
\bibliographystyle{aasjournal}

\end{document}